\documentclass[a4paper,english]{rnti}

\usepackage[T1]{fontenc}
\usepackage[utf8]{inputenc}

\usepackage{graphicx}
\usepackage{amsmath,amssymb}
\usepackage{booktabs}
\usepackage{multirow}
\usepackage{url}
\usepackage{hyperref}
\usepackage{microtype}
\usepackage{xcolor}
\usepackage{caption}
\usepackage{subcaption}
\usepackage{natbib}
\usepackage{amsthm}

\graphicspath{{img/}}

\titrecourt{Species-Aware Reweighting of Protein Similarity Graphs}
\nomcourt{D. Ozguven et al.}

\titre{Combining Sequence Alignments and Protein Embeddings Before Clustering: a Species-Aware Graph Reweighting}

\auteur{Defne Ozguven\affil{1},
        Mathilde Carpentier\affil{2},\\
        Stéphane Gançarski\affil{1},
        Lucie Bittner\affil{2},
        Hubert Naacke\affil{1}
         }

\affiliation{
    \affil{1}Sorbonne Université, CNRS, LIP6\\
    \affil{2}Sorbonne Université, MNHN, ABI\\
          firstname.lastname@sorbonne-universite.fr\\
 }

\resume{
Identifying protein functions is essential for discovering new drug targets,
understanding disease mechanisms, and explaining the biogeochemical roles of
organisms in their environments.
Since experimental characterisation cannot keep pace with sequencing, functions
are mostly inferred by grouping similar proteins and transferring known
functions to the unannotated members of each group.
Standard pipelines build a \emph{sequence similarity network}, a graph whose
edges are weighted by pairwise sequence alignment scores, and partition it with
the Markov Cluster algorithm (MCL); but alignment fails to detect distantly
related proteins, leaving many of them without any functional label.
Protein language models offer a complementary signal: across 89~million
aligned pairs, 41.5\% are close in embedding space despite low sequence
similarity, while the converse is rare. Clustering embeddings alone, however,
yields far less coherent groups.
We propose to \emph{reweight the edges of the network before clustering},
mixing the alignment score with the embedding similarity. A \emph{static}
variant applies a uniform coefficient; a \emph{dynamic} variant adapts it per
edge from statistics computed per species, damping the embedding contribution
where embeddings mostly reflect the species of origin rather than function.
On 7.4~million proteins from marine microalgae (dinoflagellates), reweighting
raises the number of unannotated proteins that can receive a function by 28 to
43\% with MCL, at a limited cost in functional homogeneity; the dynamic variant
better preserves the original structure and makes the quality of the gain
independent of the parameter setting. With the Leiden algorithm, reweighting
yields the highest homogeneity observed.
The approach applies whenever a sparse curated graph is enriched with a learned
embedding space that encodes a confounding factor.
}

\summary{%
Identifier la fonction des protéines est essentiel pour découvrir de nouvelles
cibles thérapeutiques, comprendre les mécanismes des maladies et expliquer le
rôle biogéochimique des organismes dans leur environnement.
La caractérisation expérimentale ne pouvant suivre le rythme du séquençage, les
fonctions sont le plus souvent inférées en regroupant les protéines similaires
puis en transférant les fonctions connues aux membres non annotés de chaque
groupe.
L'approche de référence partitionne avec l'algorithme de clustering de Markov
(MCL) un \emph{réseau de similarité de séquences}, graphe pondéré par des scores
d'alignement ; mais l'alignement ne détecte pas les protéines éloignées, dont
beaucoup restent sans annotation.
Les modèles de langage de protéines fournissent un signal complémentaire : sur
89~millions de paires alignées, 41,5\,\% sont proches dans l'espace des
plongements malgré une faible similarité de séquence, l'inverse étant rare.
Utilisés seuls, ces plongements produisent toutefois des groupes bien moins
cohérents.
Nous proposons de \emph{repondérer les arêtes du réseau avant le clustering}
en combinant score d'alignement et similarité des plongements, soit avec un
coefficient uniforme (variante \emph{statique}), soit avec un coefficient
adapté à chaque arête (variante \emph{dynamique}), qui atténue l'apport des
plongements lorsque ceux-ci reflètent surtout l'espèce d'origine plutôt que la
fonction.
Sur 7,4~millions de protéines de microalgues marines (dinoflagellés), la
repondération augmente de 28 à 43\,\% avec MCL le nombre de protéines non
annotées pouvant recevoir une fonction, pour une perte limitée d'homogénéité
fonctionnelle ; la variante dynamique préserve mieux la structure d'origine et
rend la qualité du gain indépendante des paramètres. Avec l'algorithme de
Leiden, la repondération atteint l'homogénéité la plus élevée observée.
L'approche s'applique dès qu'un graphe creux est enrichi par un espace de
plongements appris encodant un facteur confondant.
}

\begin{document}

\noindent\textit{This document is an extended version of a short paper
published in French in the proceedings of the EGC~2027 conference
(Extraction et Gestion des Connaissances, Revue des Nouvelles Technologies de
l'Information).}

\section{Introduction}
\label{sec:intro}

Proteins are the primary effectors of cellular function, yet the number of
experimentally characterised proteins grows far more slowly than the number
of sequences deposited in public databases: fewer than 1\% of the sequences in
UniProtKB carry experimentally supported functional
annotations~\citep{littmann2021embeddings}.
The main strategy to bridge this gap is \emph{annotation transfer}, which
is based on homology: proteins that share a common ancestor usually retain
similar molecular functions~\citep{todd2001evolution}. Accurate identification
of homologues, proteins sharing a common ancestry, is therefore central to
function prediction~\citep{boadu2025deep,littmann2021embeddings}, but also to
many other downstream analyses such as functional family
characterisation~\citep{bordin2024cath}, or the study of family
evolution~\citep{pereira2025large}.

Classical approaches to define protein clusters build a \emph{sequence
similarity network} (SSN) from all-vs-all alignments with
BLAST~\citep{altschul1990basic} or its faster alternative
DIAMOND~\citep{buchfink2015fast}, then partition the graph with the Markov
Cluster Algorithm (MCL)~\citep{enright2002efficient,van2008graph}, which is
among the most widely used clustering methods in
bioinformatics~\citep{gibbons2015evaluation}.
However, sequence similarities are known to be unreliable in the
\emph{twilight zone} of remote homology (identity below
30\%)~\citep{littmann2021embeddings,rost1999twilight}, so true functional
relatives end up disconnected and separately clustered; the edge-weighting
metric itself strongly affects
quality~\citep{gibbons2015evaluation,apeltsin2011improving}; and a
non-negligible fraction of proteins produce no alignment hit at all and are
simply absent from the network.

\emph{Protein language models} (pLMs) such as ProtT5~\citep{prottrans},
trained self-supervised on hundreds of millions of sequences, map every protein
to a dense vector without any alignment: their embeddings capture sequence
context, evolutionary conservation and implicit structure. Cosine similarity
between them proxies functional
relatedness~\citep{heinzinger2022contrastive,schutze2022nearest,littmann2021embeddings}.
Similarity can thus in principle be computed for every pair of proteins (at
high cost), including those that alignment leaves unconnected.

Embedding-based approaches, such as searching for nearest neighbours among pLM
embeddings~\citep{schutze2022nearest} or UMAP followed by
HDBSCAN~\citep{mcinnes2018umap,campello2013density}, recover links missed by
alignment but have several limitations: they define relatedness solely by
local proximity in the latent space (nearest-neighbour transfer only considers
a query's direct neighbours, and density-based clustering only groups points
lying in the same dense region).
Moreover, mean-pooled embeddings blur domain-level
relationships in multi-domain proteins~\citep{schutze2022nearest};
dimensionality reduction such as UMAP distorts global
distances~\citep{chari2023specious}; and pLM embeddings additionally encode
phylogenetic signal that confounds functional clustering in species-rich
datasets~\citep{pereira2025large}.

These failure modes, twilight-zone blindness for SSNs, proximity in the latent
space and taxonomic bias for pLMs, are largely orthogonal, which motivates
combining the two sources.
This complementarity of the two similarities has been
noted~\citep{schutze2022nearest}, but to the best of our knowledge no method
combines them at the level of the graph itself, before any clustering step.
This gap motivates our edge reweighting framework and the species cohesion
analysis that mitigates the taxonomic bias.

\paragraph{Contributions.}
Our main contributions are:
\begin{enumerate}
  \item We quantify the complementarity between sequence similarity
  and ProtT5 cosine similarity on 89~million protein pairs through correlation
  analysis and a quadrant decomposition, revealing that 41.5\% of aligned pairs
  combine below-median sequence similarity with high embedding similarity.

  \item We introduce an \textbf{edge reweighting} framework that integrates
    pLM embeddings into the SSN \emph{before} clustering, via a linear
    combination of the normalised alignment score and the ProtT5 cosine
    similarity controlled by a single parameter $\alpha$.

  \item We propose a \textbf{species cohesion analysis} that quantifies
    taxonomic bias in pLM embeddings per species, and use it to derive a
    \textbf{dynamic} per-edge $\alpha$ that automatically reduces the embedding
    contribution for species with high cohesion, making the reweighting robust
    to phylogenetic bias.
  \item We evaluate static and dynamic reweighting combined with MCL and the
    Leiden algorithm on 7.4~million dinoflagellate proteins, quantifying the
    trade-off between annotation-transfer potential and functional homogeneity,
    and the extent to which each variant depends on its parameter setting.
\end{enumerate}

The problem is not specific to biology: it arises whenever a curated but
incomplete similarity graph must be combined with a dense space learned by a
neural model that encodes a confounding factor alongside the signal of
interest; citation graphs with document embeddings capturing venue, or
interaction graphs with user embeddings capturing platform. Our contribution
reads at that level: measure the confound from the embedding geometry through
a group-cohesion statistic, then let it govern, edge by edge, how much the
learned space may influence the graph. Proteins make this measurable, since
external functional annotations provide ground truth.

The code is available on GitHub\footnote{\url{https://github.com/defneozg/protein-functional-annotation}},
and the README of the repository gives access to the data (30\,GB of raw data
and 7\,GB of embeddings).

Section~\ref{sec:data} presents the data, the similarity graph, the embeddings
and the evaluation metrics. Section~\ref{sec:empirical} establishes the
complementarity of alignments and embeddings and the species bias of the
latter. Section~\ref{sec:methods} introduces the static and dynamic
reweighting, Section~\ref{sec:results} reports and discusses the results, and
Section~\ref{sec:conclusion} concludes.

\section{Existing Methods and Data}
\label{sec:data}

\subsection{Dataset}

We work on a dataset of \textbf{7,426,058 protein sequences} from 72
dinoflagellate species, assembled from EukProt~v3~\citep{richter2022eukprot}
and METdb~\citep{niang2020metdb}.
Each sequence is a string over a 20-letter alphabet, and carries a species
label used later in the analysis.
The distribution across species is strongly unbalanced: the largest contributes
374,306 sequences, the smallest 19.
Among the dataset, 10.2\% (758,056) proteins have at least one known Gene
Ontology Molecular Function leaf term annotation.

Dinoflagellates make a demanding benchmark because reference knowledge about
them is sparse~\citep{gornik2019biochemistry}, so that most of their proteins
cannot be functionally annotated by comparison with documented sequences.
In what follows, we call \emph{dark proteins} the proteins of the dataset that
carry no GO-MF leaf annotation (89.8\%); our goal is to increase the number of
them that share a cluster with annotated proteins and could thus receive a
function by transfer.

\subsection{Sequence similarity network (SSN)}

An all-vs-all alignment was performed with DIAMOND~\citep{buchfink2015fast}
(E-value $\leq 10^{-3}$, top 25 hits per query), producing
\textbf{89,280,577 pairwise alignments} involving 6,130,531 unique proteins.
Each edge weight is derived from the E-value of the corresponding alignment,
which is the score MCL needs to cluster the graph.
The E-value is the number of alignments with at least the same score expected
by chance in a search of this size: it ranges from 0 to $+\infty$, values
close to 0 indicating highly significant similarity. Following the standard
for sequence similarity networks~\citep{enright2002efficient}, edge weights are
derived as $w_\text{seq} = -\log_{10}(\text{E-value})$, so that more
significant alignments receive heavier edges. The weight is clamped to
$[0,200]$ because extremely significant hits are reported with an E-value of
0, for which the logarithm is undefined, and because beyond $10^{-200}$
differences between E-values carry no useful biological information.
The remaining 1,295,527 proteins (17.4\%) produced no hit and are absent from
the SSN; they are nonetheless represented in the embedding space.

The Markov Cluster Algorithm (MCL)~\citep{enright2002efficient} simulates
random walks on the SSN through alternating expansion and inflation steps,
converging to a hard partition without requiring the number of clusters as
input; its inflation parameter $r$ controls granularity. It is the de-facto
standard in comparative genomics~\citep{bordin2024cath}, being scalable and
insensitive to the resolution limit of modularity-based methods.
The Leiden algorithm~\citep{traag2019louvain} has also been tested. It fixes a
known defect of the Louvain algorithm~\citep{blondel2008fast}, which can
produce badly connected communities, by adding a refinement phase that
guarantees well-connected ones. It applies both to the SSN and to $k$-NN
graphs built from embeddings.

\subsection{Protein embeddings}

ProtT5~\citep{prottrans} is a transformer encoder pre-trained on UniRef50 whose
mean-pooled per-residue outputs give a 1024-dimensional vector per protein;
cosine similarity between such vectors acts as a measure of functional
proximity~\citep{heinzinger2022contrastive,littmann2021embeddings,yeung2023tree}.
We extracted them for all 7.4~million proteins (encoder-only, half precision,
$\sim$20~hours on an A100 GPU).

UMAP~\citep{mcinnes2018umap} reduces high-dimensional data while preserving
local and global structure, and HDBSCAN~\citep{campello2013density} clusters
the result without fixing the number of clusters and while explicitly
labelling sparse points as noise, a biologically meaningful behaviour, since
dark proteins belonging to no dense neighbourhood should not contaminate a
cluster.

\subsection{Functional annotations and evaluation metrics}
\label{sec:eval}

Functional annotations were obtained by running
InterProScan~\citep{jones2014interproscan} on the full dataset, yielding
48.1~million annotation rows.
We retain GO Molecular Function (GO-MF) leaf terms~\citep{gene2004gene} as the
primary annotation type since they provide the finest-grained functional
characterisation. GO term assignments were cross-referenced with
UniProt~\citep{bateman2024uniprot} to maximise coverage.
A protein may carry several terms, in particular when it contains multiple
domains, so annotations are compared as sets rather than as single labels.

\paragraph{Evaluation metrics.} Cluster quality is assessed through:
\begin{itemize}
  \item \textbf{GO-MF homogeneity}: for each cluster containing $\geq 2$
    annotated proteins, the mean pairwise Jaccard similarity between
    GO-MF annotation sets of all member pairs. A higher homogeneity
    indicates that members share the same molecular function.
  \item \textbf{Dark-protein coverage}: the number of unannotated
    (\emph{dark}) proteins that could receive an annotation by majority-vote
    transfer from annotated members of the same cluster.
    A dark protein is \emph{receivable} if its cluster contains at least one
    annotated protein.
  \item \textbf{Filtered homogeneity}: same as GO-MF homogeneity, restricted
    to clusters in which at least 30\% of the members are annotated (e.g.\ 30
    out of 100 proteins), to avoid scores estimated from too few annotations.
\end{itemize}
Cluster-similarity metrics (ARI, NMI) are used to quantify the structural
proximity of a reweighted clustering to the MCL baseline.

\section{Empirical analysis: complementarity and bias}
\label{sec:empirical}

Three empirical facts motivate the approach: the two similarity sources
disagree, and do so asymmetrically (Section~\ref{sec:corr}); embeddings alone
cannot replace the SSN (Section~\ref{sec:embbase}); and the embedding space
carries a species bias that varies strongly across species
(Section~\ref{sec:cohesion}), which makes a uniform combination inadequate and
motivates the adaptive scheme of Section~\ref{sec:pre}.

\subsection{Complementarity of the two similarity spaces}
\label{sec:corr}
\label{sec:quadrant}

Over the 89~million aligned pairs, agreement between cosine and sequence
similarity is moderate: Pearson $r=0.399$ and Spearman $\rho=0.528$.

\begin{figure}[ht]
  \centering
  \includegraphics[width=0.8\columnwidth]{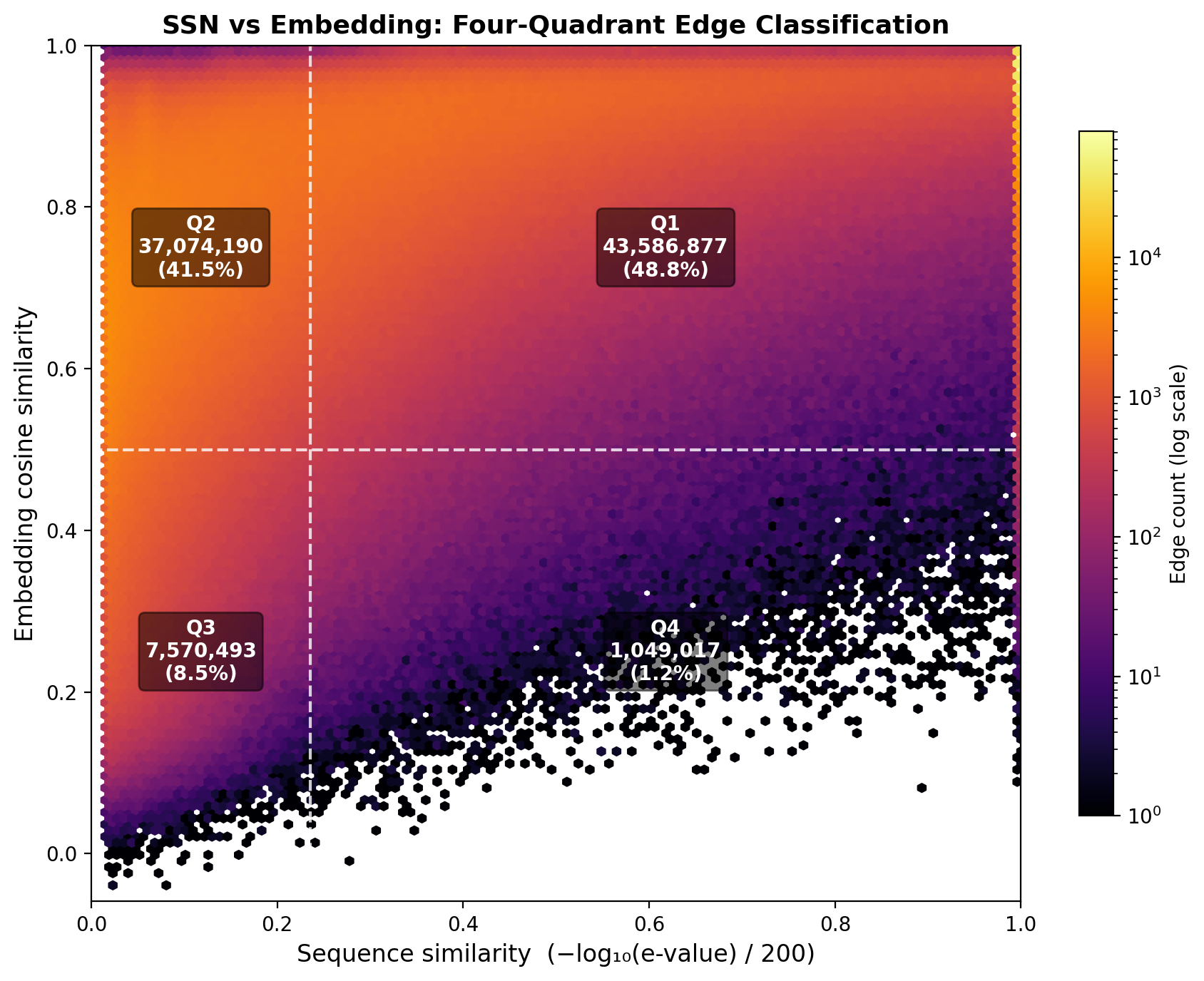}
  \caption{Density of the 89~million aligned pairs in the plane of sequence
  similarity and ProtT5 cosine similarity (brighter colours indicate more
  pairs). Dashed lines: median sequence similarity (0.236) and cosine
  similarity 0.5.}
  \label{fig:quadrant}
\end{figure}

A moderate correlation alone would not justify mixing the two signals,
since it could be due to noise.
What matters is where the two measures diverge.
We plotted all aligned pairs in the plane of normalised sequence similarity
($w_\text{seq}/200$, in $[0,1]$) and ProtT5 cosine similarity, and divided it
into quadrants at the median sequence similarity (0.236) and a cosine
threshold of 0.5, which we consider a reasonable middle-ground for assessing
similarity between embeddings (Figure~\ref{fig:quadrant}).
The results show a strongly
asymmetric picture: 41.5\% of pairs combine high cosine similarity with
low sequence similarity (quadrant Q2), whereas the converse quadrant (Q4) holds
only 1.2\% of them.
Embeddings therefore almost never contradict a strong alignment; they add
relatedness precisely in the twilight zone.

\subsection{Clustering on SSN alone}
\label{sec:ssnase}

We first apply MCL with inflation parameter $r=2$, which is the default and
recommended value.
Previous research has shown that removing low-weight edges before clustering
improves MCL results, and that the appropriate threshold depends on the weight
distribution~\citep{apeltsin2011improving}.
We evaluated three cutoffs on $w_\text{seq}$ (5, 10 and 20) on the baseline
MCL clustering.
A higher cutoff removes more low-weight edges, which reduces the number of
proteins that reach the clustering stage and increases the functional
specificity of the clusters obtained.
At $w_\text{seq} \geq 20$ the number of singletons decreases from 11,113 to 122
and mean GO-MF homogeneity increases from 0.926 to 0.931, while
annotation-transfer potential decreases from 883,147 to 792,008 receivable dark
proteins.
Homogeneity is thus only mildly sensitive to the cutoff: its increase mostly
reflects functionally heterogeneous nodes leaving the graph as the cutoff is
raised.
We use this cutoff, equivalently $\text{E-value} < 10^{-20}$, in all clustering
experiments; the baseline SSN then contains 5,304,092 proteins, the remainder
having no alignment above the threshold with any other protein of the dataset.
The cutoff is relevant to the reweighting scheme of Section~\ref{sec:pre},
where it is applied to the final edge weight rather than to $w_\text{seq}$.
It was set empirically here, but it need not be:
\citet{apeltsin2011improving} propose a heuristic that selects the threshold
automatically from the edge weight distribution, without any annotation, and
applying it at our scale is a natural way to set the cutoff on a new dataset.

\subsection{Clustering on embeddings alone}
\label{sec:embbase}

If the embedding space were a sufficient substitute for the SSN, reweighting
would be pointless. We therefore evaluate two clusterings built from ProtT5
embeddings only, without any alignment information.
\begin{itemize}
  \item \textbf{HDBSCAN} on 10-dimensional UMAP projections of ProtT5
    embeddings. UMAP uses the cosine metric with 30 neighbours, a minimum
    distance of 0 and random initialisation (spectral initialisation exceeded
    memory at this scale); HDBSCAN is run on its output with the Euclidean
    metric, a minimum cluster size of 10, 5 minimum samples and
    excess-of-mass cluster selection. HDBSCAN clusters 3,334,205 proteins
    (44.9\% of the dataset), labelling the remainder as noise, with a mean
    cluster size of 49.5 and a mean GO-MF homogeneity of 0.901, below the MCL
    baseline.
    It nonetheless assigns 488,103 proteins that the SSN leaves isolated,
    and its agreement with MCL is structural rather than pairwise
    (NMI 0.857, ARI 0.107).
  \item \textbf{Leiden algorithm} on a $k$-NN graph ($k=20$) built from ProtT5
    embeddings using FAISS~\citep{johnson2019billion} exact inner-product
    search, producing 7.4~million nodes and 72.8~million edges. At low
    resolution ($\gamma=0.01$) the Leiden algorithm clusters 99.8\% of the
    dataset and yields 1,649,532 receivable dark proteins, more than twice the
    MCL baseline, but at a much lower homogeneity (0.736).
\end{itemize}

\subsection{Species cohesion analysis}
\label{sec:cohesion}

The preceding observations argue for combining the two signals,
but do not suggest which combination method to apply.
We now characterise the degree to which ProtT5
embeddings carry taxonomic rather than functional signal, a phenomenon we
call \emph{species cohesion}, and show that it varies enough across species
to require an adaptive treatment.

\paragraph{Species cohesion definition.}
For each species $A$ in the dataset, we define its cohesion score as:
\begin{equation}
  \text{coh}(A)
  = \overline{\cos}_\text{within}(A) - \overline{\cos}_\text{cross}(A)
\end{equation}
where $\overline{\cos}_\text{within}(A)$ is the mean pairwise cosine
similarity among a random sample of proteins from species $A$, and
$\overline{\cos}_\text{cross}(A)$ is the mean cosine similarity between
proteins from $A$ and proteins from all other species.
A high score means proteins of $A$ are closer to each other than to proteins
of other species, a signature of taxonomic rather than functional
organisation; a score near zero or negative means the opposite.

\paragraph{Measurement on the dataset.}
Two sampling schemes are involved. The scores of Table~\ref{tab:cohesion} come
from a single global subsample drawn \emph{proportionally} to each species'
contribution to the dataset, so $n$ varies widely and bears no systematic
relation to the score; this keeps the cross-species reference set
representative.
The second, used by the dynamic variant, draws up to 500
proteins per species and is described in Section~\ref{sec:dynamic}.

\begin{table}[ht]
\centering
\caption{Species cohesion scores for five species spanning the observed
  range.}
\label{tab:cohesion}
\small
\begin{tabular}{lrr}
\toprule
\textbf{Species} & \textbf{$n$} & \textbf{Cohesion} \\
\midrule
\textit{Prorocentrum cordatum}    & 796  & $+0.178$ \\
\textit{Amphidinium carterae}     & 2377 & $+0.153$ \\
\textit{Apocalathium hangoei}     & 641  & $+0.049$ \\
\textit{Symbiodinium} sp.         & 441  & $-0.001$ \\
\textit{Alexandrium ostenfeldii}  & 35   & $-0.030$ \\
\bottomrule
\end{tabular}
\end{table}

Cohesion is heterogeneous: scores range from $+0.18$ to $-0.03$
(Table~\ref{tab:cohesion}). To put these values in perspective, the mean
cosine similarity between random pairs of proteins is $0.337$ for pairs from
different species, and $0.407$ for pairs from the same species (standard
deviations of the pairwise similarities: $0.142$ and $0.164$). Belonging to the
same species thus raises embedding similarity by $0.07$ on average; the most
cohesive species exceed this by a factor of about $2.5$, a shift of roughly
$1.3$ standard deviations of the cross-species distribution, driven by species
identity rather than by function. This spread is explained neither by the
number of sequences per species nor by a simple phylogenetic pattern.
A single global $\alpha$ is therefore not appropriate for all edges, which
motivates modulating the embedding contribution per edge according to the
cohesion of the species involved.

\section{Method: pre-clustering edge reweighting}
\label{sec:methods}
\label{sec:pre}

The core idea is to integrate embedding information \emph{before} clustering,
by modifying the edge weights of the SSN so that the clustering algorithm
receives a graph encoding both signals at once.
Each edge $(u,v)$ carries $w_\text{seq} = -\log_{10}(\text{E-value})$, clamped
to $[0,200]$ and normalised to $[0,1]$ as
$\tilde{w}_\text{seq} = w_\text{seq}/200$; we enrich it with the ProtT5 cosine
similarity $\cos(\mathbf{u},\mathbf{v})$, mixing the two on this common scale:
\begin{equation}
  w
  = \bigl[(1-\alpha(u,v))\,\tilde{w}_\text{seq}
           + \alpha(u,v)\,\cos(\mathbf{u},\mathbf{v})\bigr]\times 200
  \label{eq:mix}
\end{equation}
where $\alpha(u,v)\in[0,1]$, the mixing parameter, sets the share of the
embedding similarity in the edge weight ($\alpha=0$ recovers the baseline,
$\alpha=1$ uses embeddings only).
The rescaling by 200 brings the mixed weight back to the scale of
$w_\text{seq}$, so that the edge-weight cutoff and the MCL settings are
unchanged; weights of this magnitude are also those recommended by the MCL
documentation, and two proteins with a weight of 200 or more can be considered
fully similar. Another graph partitioning algorithm could also use the
normalised weight directly, although we did not study the effect of the weight
scale on other partitioning methods.
The two variants below share Equation~\ref{eq:mix} and differ only in how
$\alpha(u,v)$ is set.

\subsection{Static reweighting}
\label{sec:static}

The simplest variant sets $\alpha(u,v) = \alpha$, a single constant applied
uniformly to every edge.

\paragraph{Interaction with the edge-weight cutoff.}
Reweighting then acts in two ways. Among edges already in the thresholded
graph, those whose endpoints are close in embedding space become heavier and
more likely to stay in one cluster. Less obviously, since the cutoff of
Section~\ref{sec:ssnase} applies to the \emph{reweighted} weight, an edge whose
sequence weight falls just short of it ($w_\text{seq}$ slightly below 20, that
is $\tilde{w}_\text{seq} < 0.1$) is re-admitted whenever its cosine similarity
lifts the mixed weight above the threshold. The clustered population
therefore grows with $\alpha$: 5,304,092 proteins at baseline against 6,114,024
at $\alpha=0.1$. This second effect is the main reason reweighting recovers
twilight-zone relationships, and it must be kept in mind when interpreting
coverage gains (Section~\ref{sec:results}).

Static reweighting is cheap ($\sim$8~min for 89M edges on a MacBook M1 Pro
with 16\,GB RAM) and has a single hyperparameter, but applies $\alpha$
uniformly, regardless of whether the embedding signal is trustworthy for the
pair at hand; which, as Section~\ref{sec:cohesion} shows, it often is not.

\subsection{Dynamic reweighting}
\label{sec:dynamic}

The dynamic variant replaces the global $\alpha$ with a per-edge coefficient
$\alpha(u,v)$, automatically reduced when the embedding signal is expected to
be unreliable, defined as the product of a bound $\alpha_{\max}$ and two
factors:
\begin{equation}
  \alpha(u,v) = \alpha_{\max}
    \cdot f_\text{dist}(A,B)
    \cdot f_\text{coh}(A,B)
  \label{eq:alpha_dynamic}
\end{equation}
where $A$ and $B$ are the species of $u$ and $v$, and $\alpha_{\max}$ bounds
the embedding contribution as $\alpha$ does in the static variant.
Per-species statistics are precomputed once from up to 500 proteins per
species, a size at which the estimated mean is already stable across repeated
subsamples (standard deviation below $0.006$), and cached; reweighting is then
a single streaming pass over the 89M edges ($\sim$29~min on the same laptop,
against $\sim$8~min for the static variant).
As for the static $\alpha$, the best value of $\alpha_{\max}$ depends on the
dataset and is set empirically.

\paragraph{Distance factor $f_\text{dist}$.}
Proteins from phylogenetically distant species have usually diverged
substantially, making cosine similarity a less reliable guide there. We
quantify inter-species distance through the \emph{cosine drop}:
\begin{equation}
  \text{drop}(A,B)
  = \overline{\cos}_\text{within}(A) - \overline{\cos}_\text{cross}(A,B)
\end{equation}
where $\overline{\cos}_\text{cross}(A,B)$ is the mean cosine similarity
between a sample of proteins from $A$ and a sample from $B$, with $A$ the
species of the query and $B$ that of the subject. The drop is thus asymmetric,
measuring how far $B$ lies relative to the dispersion of $A$, so that
$f_\text{dist}(A,B)$, and hence $\alpha(u,v)$ and $\alpha(v,u)$, may differ.
Our implementation handles this general case: when both alignment directions
are present, both drops and both weights are computed, and the two directed
weights of a pair may differ. MCL then symmetrises the graph by keeping the
maximum of the two weights (option \texttt{-ri max}), the rule already applied
when building the symmetric SSN, so the clustered graph carries a single weight
per edge.

A large drop means $A$ and $B$ are well separated in embedding space, which the
distance factor penalises with an exponential decay:
\begin{equation}
  f_\text{dist}(A,B)
  = \exp\!\left(-\frac{\text{drop}(A,B)}{\tau}\right)
\end{equation}
The decay constant $\tau>0$ controls the suppression rate: at $\tau=0.05$, a
drop of $0.05$ leaves $f_\text{dist}=e^{-1}\approx0.37$ and a drop of $0.10$
leaves $e^{-2}\approx0.14$.

\paragraph{Cohesion factor $f_\text{coh}$.}
Even between close species, high cohesion means the embeddings of one or both
are organised by taxonomy rather than function. We discount the embedding
contribution by the larger of the two cohesion scores:
\begin{equation}
  f_\text{coh}(A,B) = \operatorname{clamp}\!\left(
    1 - \frac{\max\!\bigl(\text{coh}(A),\,\text{coh}(B)\bigr)}
             {\text{coh}_{p90}},\;0,\;1
  \right)
\end{equation}
where $\text{coh}_{p90}$, the 90th percentile of cohesion scores, normalises
the ratio. Low-cohesion species leave $f_\text{coh}\approx1$; at or above the
90th percentile $f_\text{coh}\to0$ and the edge reverts to the sequence-only
weight.

\section{Results and discussion}
\label{sec:results}

\subsection{Baselines}
\label{sec:baseline}

\paragraph{MCL baseline.}
MCL ($r=2.0$) on the SSN thresholded at $w_\text{seq}\geq20$
(Section~\ref{sec:ssnase}) serves as our reference (Table~\ref{tab:summary}).
This produces 492,965 clusters with a mean size of 10.8 proteins and a mean
GO-MF homogeneity of 0.931, and 792,008 unannotated \textit{dark} proteins
are candidates for annotation transfer.

\paragraph{Leiden baseline.}
We also run the Leiden algorithm on the same SSN, with a Constant Potts Model
resolution parameter $\gamma=0.1$ that maximises homogeneity in the range
$[0.001, 0.5]$; the same value is used for all reweighted graphs.
Since it is tuned on the evaluation metric, this setting favours the baseline.
This baseline reaches a homogeneity of 0.932, comparable to MCL, but assigns
only 929,109 proteins to clusters (against 5,304,092 for MCL) with a mean
cluster size of 2.7 and 45,888 receivable dark proteins.
The Leiden algorithm applied directly to the SSN therefore produces coherent
but very small groups with limited annotation-transfer potential.

\subsection{Overview}
Table~\ref{tab:summary} summarises all configurations evaluated on the
dinoflagellate dataset, with the two baselines and the embedding-only
clusterings of Section~\ref{sec:embbase}. We assess whether combining both
signals increases coverage while keeping homogeneity close to the SSN baseline.
For readability, the table reports a few representative values of $\alpha$;
the full sweep of $\alpha$ with a step of 0.1, and the resulting trade-off
curve between coverage and homogeneity, are provided with the code.

\providecommand{\thd}[1]{\textbf{\begin{tabular}[b]{@{}c@{}}#1\end{tabular}}}
\begin{table}[htb]
\centering
\caption{Summary of all configurations ($\alpha$ stands for $\alpha_{\max}$ in
  dynamic rows). Emb.\ only: clustering of ProtT5 embeddings without SSN.
  Metrics: Section~\ref{sec:eval}; ---: not applicable or not computed.}
\label{tab:summary}
\small
\setlength{\tabcolsep}{4.5pt}
\begin{tabular}{@{}lccrrccr@{}}
\toprule
\thd{Configuration} & \thd{$\alpha$} & \thd{$\tau$} & \thd{Clusters} & \thd{Mean\\size}
  & \thd{GO\\hom.} & \thd{Filtered\\hom.} & \thd{Dark\\rec.} \\
\midrule
MCL baseline     & --- & --- & 492,965 & 10.8 & 0.931 & 0.948 & 792,008 \\
\qquad Static     & 0.1 & --- & 467,267 & 13.1 & 0.917 & 0.943 & 1,034,602 \\
\qquad Static     & 0.5 & --- & 413,033 & 14.8 & 0.906 & 0.940 & 1,132,386 \\
\qquad Dynamic    & 0.3 & 0.05 & 473,085 & 13.0 & 0.917 & 0.943 & 1,010,258 \\
\qquad Dynamic    & 0.3 & 0.10 & 467,143 & 13.1 & 0.916 & 0.943 & 1,017,328 \\
\qquad Dynamic    & 0.5 & 0.05 & 460,606 & 13.3 & 0.915 & 0.942 & 1,021,094 \\
\qquad Dynamic    & 0.5 & 0.10 & 453,491 & 13.5 & 0.914 & 0.942 & 1,036,312 \\
\midrule
Leiden baseline  & --- & --- & 346,391 &  2.7 & 0.932 & 0.932 &  45,888 \\
\qquad Static     & 0.1 & --- & 752,726 &  7.2 & \textbf{0.947} & \textbf{0.956} & 466,789 \\
\qquad Static     & 0.5 & --- & 560,094 & 10.3 & 0.932 & 0.948 & 649,342 \\
\qquad Dynamic    & 0.3 & 0.05 & 730,664 & 7.6 & 0.945 & 0.954 & 487,759 \\
\qquad Dynamic    & 0.3 & 0.10 & 723,745 & 7.7 & 0.944 & 0.954 & 494,606 \\
\qquad Dynamic    & 0.5 & 0.05 & 667,249 & 8.5 & 0.942 & 0.953 & 529,864 \\
\qquad Dynamic    & 0.5 & 0.10 & 655,478 & 8.7 & 0.941 & 0.952 & 539,942 \\
\midrule
Emb.\ only: HDBSCAN & --- & --- &  67,350 & 49.5 & 0.901 & 0.593 & 902,731 \\
Emb.\ only: Leiden $k$-NN & --- & --- & 116,315 & 63.7 & 0.736 & 0.893 & 1,649,532 \\
\bottomrule
\end{tabular}
\end{table}

\subsection{Does reweighting increase annotation-transfer potential?}
\label{sec:res_coverage}

\paragraph{Effect on dark-protein coverage.}
Both variants substantially increase the number of dark proteins available for
annotation transfer.
With static reweighting at $\alpha=0.1$, the gain is $+242{,}594$ proteins
(from 792,008 to 1,034,602); at $\alpha=0.5$ it reaches $+340{,}378$.
Dynamic reweighting is slightly more conservative: at
$(\alpha_{\max}=0.5,\tau=0.10)$ the gain is $+244{,}304$, representing a
\textbf{30\% increase} relative to baseline.

\paragraph{Attributing the gain.}
These figures must be read with care, since reweighting changes the clustered
population itself: roughly 810,000 proteins enter the graph that the
sequence-only pipeline discarded (Section~\ref{sec:static}), so part of the
gain comes from proteins previously absent from the clustering rather than
from a better organisation of those already present.
Two observations indicate that enlargement of the clustered population does not
account for the gain on its own.
First, the number of mixed clusters decreases (32,831 to 30,158 at
$\alpha=0.1$), so the additional receivable proteins are absorbed into fewer,
larger annotated clusters rather than distributed across new ones.
Second, dark proteins that were already receivable before reweighting remain in
clusters of comparable homogeneity, as the next paragraph shows, which would
not be observed if the reweighted clustering diluted existing groups.
Quantifying each contribution separately would require tracking every protein
across graphs of different support (Section~\ref{sec:discussion}).

\paragraph{Quality of the gain.}
An increase in receivable proteins is informative only if the receiving
clusters are functionally coherent. We therefore classify clusters as
\emph{strong} (homogeneity $\geq 0.8$) or \emph{weak} ($<0.5$, or not
evaluable for lack of annotated members) and measure the transitions of dark
proteins between these classes.
Dynamic reweighting at $\alpha_{\max}=0.3$,
$\tau=0.05$ adds 218,250 receivable proteins.
The outcome is heterogeneous. Among the newly receivable proteins, 43.4\% are
assigned to strong clusters and 50.6\% to weak or non-evaluable ones, so
approximately half of the additional potential corresponds to clusters from
which annotation transfer cannot be considered reliable, and is better
interpreted as a set of candidates requiring further validation.
The effect on proteins already receivable before reweighting is largely
conservative: of the 53.5\% located in strong clusters at baseline, 94.9\%
remain in strong clusters after reweighting, and 6.8\% of those previously in
non-evaluable clusters move to a strong one. Downgrades from strong to medium
or weak clusters (3.3\% of baseline strong) are more than offset by upgrades,
so that the number of shared dark proteins in strong clusters slightly
increases overall ($+3{,}043$), indicating that coverage increases without a
net degradation of the existing candidates.

\subsection{Does reweighting preserve functional homogeneity?}
\label{sec:res_homogeneity}

Not entirely: raising $\alpha$ lowers mean GO-MF homogeneity, since cosine
similarity conflates functional and taxonomic proximity.
The decrease is larger under static reweighting (0.931 to 0.906 at
$\alpha=0.5$) than under dynamic reweighting (0.914--0.917 across all
$\alpha_{\max}$), whose cohesion and distance factors suppress the embedding
contribution on unreliable pairs.
Filtered homogeneity degrades much less in both cases (from 0.948 to 0.940 for
static at $\alpha=0.5$, and to 0.942--0.943 for dynamic),
so the loss is concentrated in sparsely annotated clusters, whose homogeneity
is estimated from few annotated proteins.

The partition also coarsens, and the two variants differ markedly here: mean
cluster size increases from 10.8 to 14.8 proteins under static reweighting at
$\alpha=0.5$, against 13.5 for dynamic reweighting in its most permissive
setting.
Since larger clusters mechanically increase the probability that a dark protein
shares a cluster with an annotated one, part of the larger coverage gain
reported in Section~\ref{sec:res_coverage} for static reweighting is
attributable to coarser clusters rather than to better ones.

\subsection{Does cohesion-aware reweighting improve on a uniform one?}
\label{sec:res_dynamic}

The dynamic variant was designed to make the embedding contribution depend on
how trustworthy the embedding signal is for the species involved.
Three observations characterise its behaviour.

\begin{figure}[ht]
  \centering
  \includegraphics[width=\columnwidth]{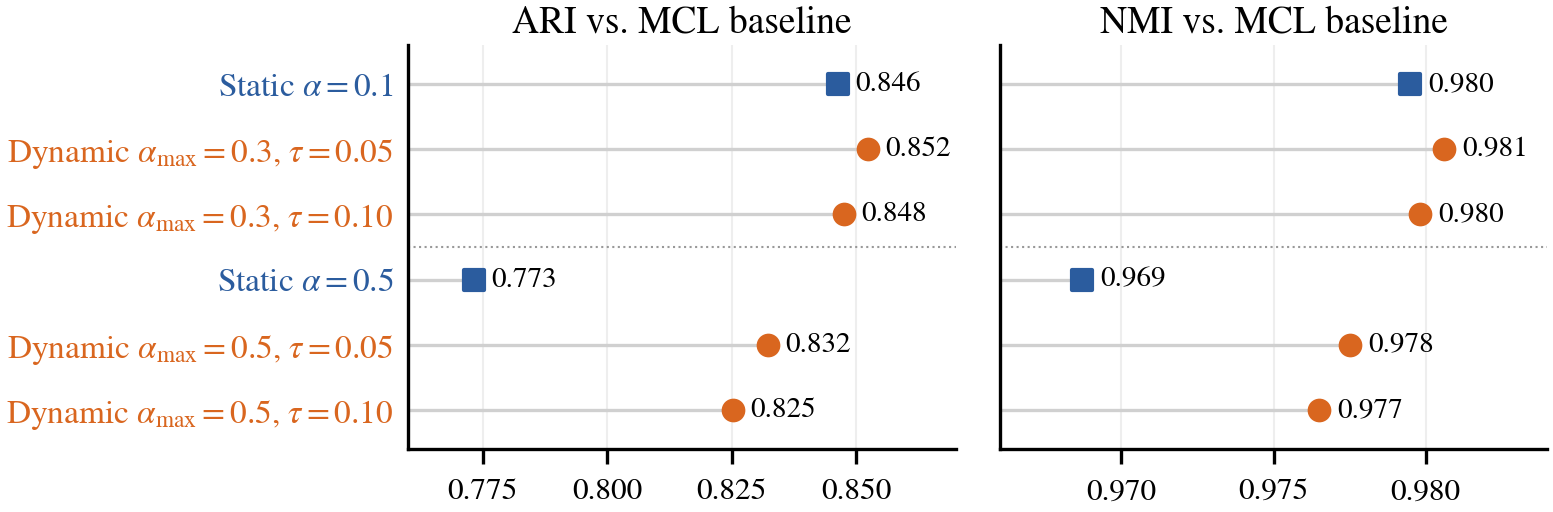}
  \caption{Adjusted Rand Index (ARI) and Normalized Mutual Information (NMI)
  between baseline MCL, static reweighting ($\alpha\in\{0.1,0.5\}$) and
  dynamic reweighting ($\alpha_{\max}\in\{0.3,0.5\}$,
  $\tau\in\{0.05,0.10\}$).}
  \label{fig:ari}
\end{figure}

\paragraph{Structural fidelity.}
Figure~\ref{fig:ari} compares the Adjusted Rand Index (ARI) of reweighted
clusterings with the MCL baseline.
Under static reweighting, ARI drops
sharply as the embedding weight grows, from 0.846 at $\alpha=0.1$ to 0.773 at
$\alpha=0.5$. Dynamic reweighting is far less sensitive: at
$\alpha_{\max}=0.5$ it retains an ARI of 0.825--0.832 depending on $\tau$,
well above the static variant at the same level. At $\alpha_{\max}=0.3$ it
reaches 0.848--0.852, matching or slightly exceeding the most conservative
static setting, while allowing an embedding weight up to three times larger
on the edges where the embedding signal is deemed reliable. The per-edge
modulation thus integrates more embedding information without departing
further from the baseline structure.

\paragraph{Stability of the coverage quality.}
Under static reweighting, the share of newly receivable proteins assigned to a
strong cluster falls from 44.2\% at $\alpha=0.1$ to 41.5\% at $\alpha=0.5$:
additional coverage comes at decreasing quality. Under dynamic reweighting it
stays within 43.4--43.9\% across all $(\alpha_{\max},\tau)$ settings. The
dynamic variant thus does not route more proteins to strong clusters, but makes
the quality of the gain independent of the parameter setting, a useful property
when no ground truth is available to tune the embedding weight.

\paragraph{Parameter sensitivity.}
For dynamic reweighting, varying $\tau$ at fixed $\alpha_{\max}$ produces only
marginal changes in homogeneity ($<0.003$), while varying $\alpha_{\max}$
accounts for most of the variation. This robustness to $\tau$ is an important
practical advantage: practitioners can tune only $\alpha_{\max}$ without an
exhaustive grid search over $\tau$.

\subsection{Does the result hold under a change of algorithm?}
\label{sec:res_leiden}

Everything above concerns MCL. If reweighting exploited a specific property of
Markov clustering, its scope would be limited, so we repeat the experiment
with the Leiden algorithm on the same reweighted graphs.

Static reweighting at $\alpha=0.1$ then yields the highest functional
homogeneity observed in any condition, 0.947 mean GO-MF (0.956 filtered),
together with over 420,000 additional receivable dark proteins relative to the
Leiden baseline (from 45,888 to 466,789).
Neither the SSN nor the embeddings alone reach this result
(Table~\ref{tab:summary}); reweighting produces larger well-connected
communities that remain functionally coherent.
The two algorithms therefore serve different ends: the Leiden algorithm with
static reweighting at low $\alpha$ maximises homogeneity, while MCL with
dynamic reweighting balances homogeneity, coverage and structural fidelity.
High-confidence annotation transfer favours the former, maximal coverage of
dark proteins the latter.

\subsection{Limitations}
\label{sec:discussion}

The attribution issue raised in Section~\ref{sec:res_coverage} is the main
limitation of this evaluation: we cannot separate the improvement in grouping
from the enlargement of the clustered population.
Doing so would require an evaluation restricted to the intersection of the two
protein sets, or a paired analysis at constant support.
Beyond this issue, our GO-MF annotations come from InterProScan rather than
experiment, and homogeneity is computable only for clusters with $\geq2$
annotated members, leaving most fully dark clusters unevaluated. Larger pLMs
than the ProtT5 encoder might yield more discriminative cosine
similarities, and no biological threshold currently establishes when a transfer
from a mixed-homogeneity cluster is safe.
Several hyperparameters (the edge-weight cutoff, $\alpha$ or $\alpha_{\max}$,
and $\tau$) were set on this dataset, which may limit the direct transfer of
the chosen values to another one. Adapting them is nonetheless
straightforward: it only requires re-running the pipeline, which takes about
two hours on our dataset of several million nodes, and the approach itself is
generic, applying as soon as embeddings and a pairwise similarity score are
available.

Finally, our reweighting only modifies existing alignment edges: the 17.4\% of
proteins with no alignment hit remain outside the graph.
The dynamic formula could be extended to \emph{create} edges between proteins
close in embedding space but absent from the alignment file.

\section{Conclusion}
\label{sec:conclusion}

Reweighting sequence similarity network edges with pLM cosine similarity
substantially increases annotation-transfer potential at a limited cost in
functional homogeneity.
Over 89~million aligned pairs, 41.5\% combine high cosine similarity with
low sequence similarity while the converse is rare: embeddings add relatedness
where sequence similarity is weak rather than contradicting alignments.

Our framework mixes the normalised alignment score and the cosine similarity
directly on the graph, before clustering.
A uniform coefficient raises annotation-transfer potential by up to 43\% over
the MCL baseline, but at a homogeneity of 0.906 and with a gain whose
reliability decreases as the coefficient grows.
A per-edge coefficient driven by a species cohesion analysis preserves
structure better (ARI 0.83--0.85, against 0.77--0.85 for the static variant),
loses less homogeneity, and keeps the quality of the gain independent of the
parameter setting.
The Leiden algorithm on the reweighted graph reaches the highest homogeneity
observed (0.947 mean GO-MF), while MCL with dynamic reweighting offers the best
overall balance.
All methods scale to millions of proteins and tens of millions of edges.

Beyond proteins, the pattern is general: whenever a sparse curated similarity
graph is enriched with a dense learned space, that space is likely to encode a
confounding factor, here the species of origin, that a uniform combination
will propagate into the partition without being detected.
Our cohesion statistic needs only group labels and the embeddings themselves,
and the per-edge modulation it drives is agnostic to the clustering algorithm.
Whether the same construction transfers to other settings where such group
labels are available remains to be tested.
A complementary direction, left for future work, is post-clustering
refinement, using embeddings to merge or split SSN clusters rather than to
modify the graph beforehand.

\bibliographystyle{rnti}
\bibliography{biblio2}

\end{document}